\documentclass[%
  reprint,
  amsmath,amssymb,
  aps,
  prd,
  superscriptaddress,
  floatfix
]{revtex4-2}
\usepackage{graphicx}
\usepackage{dcolumn}
\usepackage{bm}
\usepackage{xcolor}
\usepackage[caption=false]{subfig}
\usepackage[colorlinks=true,linkcolor=blue,citecolor=blue,urlcolor=blue]{hyperref}

\newcommand{\numu}{\nu_\mu}
\newcommand{\Pmm}{P_{\mu\mu}}
\newcommand{\Kmax}{K_3^{\max}}
\newcommand{\Umu}[1]{|U_{\mu #1}|^2}
\newcommand{\GeV}{\mathrm{GeV}}
\newcommand{\km}{\mathrm{km}}
\newcommand{\eVsq}{\mathrm{eV}^2}
\newcommand{\globes}{\textsc{GLoBES}}

\begin{document}

\preprint{APS/123-QED}

\title{Approaching the L\"uders bound of the Leggett–Garg inequality\\ with near-maximal atmospheric leptonic mixing}

\author{Son Cao}
\affiliation{Institute For Interdisciplinary Research in Science and Education, ICISE, Quy Nhon Nam, 55131, Gia Lai, Vietnam}
\author{Ngoc Tran}
\affiliation{Institute For Interdisciplinary Research in Science and Education, ICISE, Quy Nhon Nam, 55131, Gia Lai, Vietnam}
\author{Duc Quach}
\affiliation{Aix Marseille University,  3 place Victor Hugo, 13331 Marseille Cedex 3, France}

\date{\today}

\begin{abstract}
For any dichotomic projective measurement  based on the time evolution of a single system, the quantum-mechanical value of the three-time Leggett--Garg parameter is not just set apart the classical system with inequality $K_3<1$, but limited by the L\"uders bound $K_3\le 3/2$. We show that muon-neutrino \emph{disappearance}  is a nearly ideal system for approaching this bound. Using the exact three-flavor survival probability in vaccuum, we find that (i) the intermediate measurement must be placed at half the total baseline, $L_2=L_3/2$; (ii) the optimal oscillation phase is formed as $\Delta m^2_{31}L_3/(4E)=\tfrac{\pi}{3}\bigl[1+\epsilon\,\Umu{2}/(1-\Umu{3})\bigr]$
with $\epsilon=\Delta m^2_{21}/\Delta m^2_{31}$; and (iii) the maximal violation is expressed as $\Kmax 
= \tfrac32-2(\Umu{3}-\tfrac12)^2$ up to $\mathcal{O}(\epsilon^2)$.
Because the atmospheric leptonic mixing angle $\theta_{23}$ is close to maximal, $\Kmax$ lies within $1.5\%$ of the L\"uders bound over the entire allowed range of $\theta_{23}$ and reach the peak at $\sin^2\theta_{23}=1/(2\cos^2\theta_{13})$. Given the stationarity assumption of measurement, the two interval correlators coincide, so that $K_3=4\Pmm(L_3/2,E)-2\Pmm(L_3,E)-1$ can be measured at a single neutrino energy bin with only two detectors. For the J-PARC neutrino beam and upcoming gigantic Hyper-Kamiokande ($L_3=295$~km) detector, an additional water Cherenkov detector at $147.5$~km on the same off-axis realizes this test at $E\simeq0.88$~GeV without the energy-as-time proxy of single-detector analyses. A numerical simulation shows that the measured violation can be affected slightly due to the energy reconstruction and background inclusion, with $K_3\simeq1.46 \pm 0.03$ per $50$~MeV bin. In addition, the same detector helps to improve the Hyper-Kamiokande sensitivity to the neutrino mass ordering determination and to the leptonic CP violation search.
\end{abstract}

\maketitle

\section{Introduction}
\label{sec:intro}

In 1985, using the temporal correlations of single system evolution, Leggett and Garg~\cite{leggett1985quantum} proposed to test the conjunction of two assumptions that underlie our classical picture of the macroscopic world: \emph{macrorealism per se} (MR), according to which a system that can be in two or more macroscopically distinct states is at any time, and \emph{non-invasive measurability} (NIM), according to which that state can in principle be determined without disturbing the subsequent evolution. The resulting Leggett--Garg inequalities (LGIs) play for temporal correlations the role that Bell inequalities~\cite{bell1964einstein} play for spatially separated systems; see Ref.~\cite{emary2014leggett} for a comprehensive review. Quantum mechanics violates the LGIs, but not arbitrarily: for a dichotomic observable measured, according to the L\"uders rule~\cite{Budroni:2014}, the three-time Leggett--Garg parameter obeys an upper bound $K_3\le3/2$. This value is reached only by an effectively two-level system with maximal mixing.

Neutrino flavor oscillations~\cite{gangopadhyay2013probing,formaggio2016violation,fu2017testing,naikoo2019leggett,groth2025neutrino,alam2026exploring} are an interesting arena for the LGI tests. The central keys are coherence of neutrino states maintained over hundreds of kilometers, distinctive flavor of a detected neutrino as a natural dichotomic observable, and the well-understood dynamical evolution. Formaggio \emph{et al.}~\cite{formaggio2016violation} reported a violation of the LGI with MINOS data, Fu and Chen~\cite{fu2017testing} performed an analogous analysis of Daya Bay's reactor neutrino data, the three-flavor generalization was discussed in Ref.~\cite{naikoo2019leggett}, and the statistical interpretation of such tests was re-examined in Ref.~\cite{groth2025neutrino}. Recently, the potential of current and future long-baseline experiments has been quantified in Ref.~\cite{alam2026exploring}. All these analyses share two features. First, a single detected neutrino cannot be measured sequentially, so the test relies on \emph{stationarity} assumption: two-time correlators are assumed to depend only on the propagation interval, and are reconstructed from an ensemble of identically prepared neutrinos. Second, because one far detector provides only one fixed baseline $L$, the role of time is replaced by the neutrino energy $E_i$: correlators belonging to different time intervals are extracted from different bins of the driving oscillation phase $L/E_i$, of the same spectrum. This energy-as-time proxy is practical, but it implies that the three correlators entering $K_3$ are measured on different sub-ensembles of the beam, with different fluxes, cross sections and detector responses.

In this paper, we point out that the near-maximal value of the atmospheric mixing angle $\theta_{23}$ makes $\numu$ \emph{disappearance}  an almost ideal realization of a maximally mixed two-level system, so that the LGI violation it produces can come very close to the L\"uders bound. We then show that the geometry that maximizes the violation, an intermediate measurement at exactly half the total baseline, also removes the need for the energy proxy: with one detector at $L_3$ and one at $L_3/2$, all three correlators are measured at the same neutrino energy. For the J-PARC neutrino beam and Hyper-Kamiokande (Hyper-K)~\cite{hyper2015physics,abe2018hyper} this suggests an additional detector near $147.5$~km.

Our paper is structured as follows. In Sec.~\ref{sec:optimal}, we derive an exact closed form for $K_3$ in three-flavor vacuum oscillations and prove that the optimal placement of the intermediate measurement is $L_2=L_3/2$ for any mixing parameters. We obtain analytic expressions in Sec.~\ref{sec:theta23} for the optimal oscillation phase and for the maximal violation, $\Kmax$, and show that it is maximized at $\sin^2\theta_{23}=1/(2\cos^2\theta_{13})$, very close to the present best fit. We then show in Sec.~\ref{sec:twobaseline} how the symmetric two-detector configuration turns every energy bin into an independent, same-energy LGI test and provides an in situ check of stationarity. We estimate the experimental sensitivity with an event-level \globes{} simulation of Hyper-K with a mid-baseline detector in Sec.~\ref{sec:simulation}. Finally, we discuss the interpretation and remaining loopholes in Sec.~\ref{sec:discussion} and conclude in Sec.~\ref{sec:conclusion}.

\section{Leggett--Garg inequality for neutrino flavor oscillations}
\label{sec:framework}

Considering a dichotomic observable $Q=\pm1$ measured at times $t_1<t_2<t_3$, the two-time correlators are defined as $C_{ij}=\langle Q(t_i)Q(t_j)\rangle$. Under MR and NIM assumptions, the correlators
can be written as moments of a joint probability distribution of $Q_1,Q_2,Q_3$, which implies~\cite{leggett1985quantum,emary2014leggett}
\begin{equation}
  K_3 \equiv C_{12}+C_{23}-C_{13}\le 1 .
  \label{eq:LGI}
\end{equation}
In quantum mechanics, for projective dichotomic measurements obeying the L\"uders rule, one has $K_3\le 3/2$ for systems of any dimension~\cite{Budroni:2014}. For a two-level system precessing with an angular frequency $\Omega$ and equal measurement intervals $\tau$, $K_3=2\cos\Omega\tau-\cos2\Omega\tau$, which reaches the maximum of $3/2$ at $\Omega\tau=\pi/3$~\cite{emary2014leggett}.

For neutrino evolution, we take $Q=+1$ if the neutrino is found in the $\numu$ state and $Q=-1$ otherwise. The projector onto $Q=-1$ is degenerate (it projects onto the $\nu_e$--$\nu_\tau$ subspace), and the L\"uders rule applies. For an initial $\numu$ state and for a measurement at time $t_i$
that prepares the system in the corresponding flavor subspace, the quantum correlator for the interval $t_j-t_i$ is
\begin{equation}
  C_{ij} = 2\Pmm(L_j-L_i,E)-1 ,
  \label{eq:Cij}
\end{equation}
where we have replaced times by distances, $t\simeq L$ for relativistic limit, and assumed
stationarity, i.e.\ that $C_{ij}$ depends only on the interval $L_j-L_i$~\cite{formaggio2016violation,emary2014leggett}. With the source at $L_1=0$ and measurements at $L_2$ and $L_3$,
\begin{equation}
  K_3 = 2\bigl[\Pmm(L_2)+\Pmm(L_3-L_2)-\Pmm(L_3)\bigr]-1 .
  \label{eq:K3P}
\end{equation}

In vacuum the $\numu$ survival probability depends only on the moduli of the muon row of the Pontecorvo--Maki--Nakagawa--Sakata (PMNS) matrix $U$~\cite{maki1962remarks,pontecorvo1968neutrino},
\begin{equation}
  \Pmm(L,E) = 1-4\sum_{i<j}\Umu{i}\Umu{j}\,
  \sin^2\!\Bigl(\phi_{ij}\frac{L}{L_3}\Bigr),
  \label{eq:Pmm}
\end{equation}
with the oscillation phases driven by the baseline,
\begin{equation}
  \phi_{ij}\equiv\frac{\Delta m^2_{ji}L_3}{4E}
  \simeq 1.267\,\frac{\Delta m^2_{ji}[\eVsq]\,L_3[\km]}{E[\GeV]} .
  \label{eq:phi}
\end{equation}
We write $\phi\equiv\phi_{31}$ and $\epsilon\equiv\Delta m^2_{21}/\Delta m^2_{31}$, so that $\phi_{21}=\epsilon\phi$ and $\phi_{32}=(1-\epsilon)\phi$ for the normal ordering of neutrino mass eigenstates $m_1<m_2<m_3$. In the limit $\epsilon\to0$, the survival probability reduces to the effective two-flavor form
\begin{align}
  \Pmm &\simeq 1-\sin^22\theta_{\mu\mu}\sin^2\!\Bigl(\phi\frac{L}{L_3}\Bigr),
  \label{eq:P2f}\\
  \sin^22\theta_{\mu\mu}&\equiv4\Umu{3}\bigl(1-\Umu{3}\bigr),
  \label{eq:s2mm}
\end{align}
with $\Umu{3}=\cos^2\theta_{13}\sin^2\theta_{23}$; $\sin^22\theta_{\mu\mu}$ is the effective \emph{disappearance} amplitude which can be measured directly with most neutrino oscillation experiments. 

Unless stated otherwise we use $\theta_{12}=33.68^\circ$, $\theta_{23}=48.5^\circ$, $\theta_{13}=8.52^\circ$, $\delta_{\rm CP}=0$, $\Delta m^2_{21}=7.49\times10^{-5}\,\eVsq$ and
$\Delta m^2_{31}=2.534\times10^{-3}\,\eVsq$ (normal ordering)~\cite{esteban2024nufit}, for which $\epsilon=0.0296$. All analytic statements below have been checked against a direct numerical evaluation of Eq.~\eqref{eq:K3P} with the full three-flavor evolution operator, including constant-density matter effects where stated.

\section{Exact three-flavor result and the optimal geometry} \label{sec:optimal}
Let $r\equiv L_2/L_3\in(0,1)$ and $w_{ij}=\Umu{i}\Umu{j}$. Inserting Eq.~\eqref{eq:Pmm} in
Eq.~\eqref{eq:K3P} and using the identity $\sin^2(a+b)-\sin^2a-\sin^2b=2\sin a\sin b\cos(a+b)$, we obtain
\begin{equation}
  K_3(r,E) = 1+16\sum_{i<j} w_{ij}\,
  \cos\phi_{ij}\,\sin(r\phi_{ij})\,\sin\bigl((1-r)\phi_{ij}\bigr).
  \label{eq:K3master}
\end{equation}
Eq.~\eqref{eq:K3master} is exact for vacuum oscillations under the stationarity assumption. Each mass-squared splitting contributes a term of the universal two-level form, weighted by $w_{ij}$. This equation is invariant under $r\to1-r$, i.e.\ under exchange of the two measurement intervals. Consequently,
\begin{equation}
  \frac{\partial K_3}{\partial r}
  = 16\sum_{i<j} w_{ij}\,\phi_{ij}\cos\phi_{ij}\,
    \sin\bigl((1-2r)\phi_{ij}\bigr)
  \label{eq:dKdr}
\end{equation}
vanishes at $r=1/2$ for every term separately, and hence for arbitrary mixing angles, neutrino mass-squared splittings, and energy. The second derivative at $r=1/2$,
\begin{equation}
  \left.\frac{\partial^2K_3}{\partial r^2}\right|_{r=1/2}
  = -32\sum_{i<j} w_{ij}\,\phi_{ij}^2\cos\phi_{ij},
  \label{eq:d2Kdr2}
\end{equation}
is negative whenever the dominant atmospheric phase satisfies $\cos\phi >0$. Therefore,
\begin{equation}
  L_2 = \tfrac12 L_3
  \label{eq:geometry}
\end{equation}
is the optimal intermediate baseline. This is the neutrino analogue of the equal-interval protocol known to maximize $K_3$ for a qubit~\cite{emary2014leggett}. It is worthy to emphasize that the three-flavor structure does not alter it since the condition holds term by term. In the two-flavor limit the
global maximum over $(r,\phi)$ is attained at $(1/2,\pi/3)$.

\begin{figure*}[t]
  \centering
  \subfloat[two-flavor\label{fig:heatmap2f}]{%
    \includegraphics[width=0.48\textwidth]{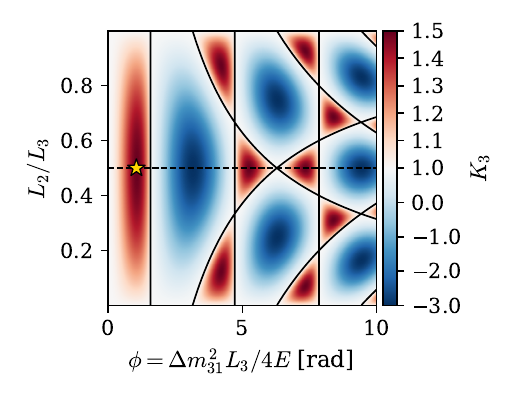}}
  \hfill
  \subfloat[three-flavor\label{fig:heatmap3f}]{%
    \includegraphics[width=0.48\textwidth]{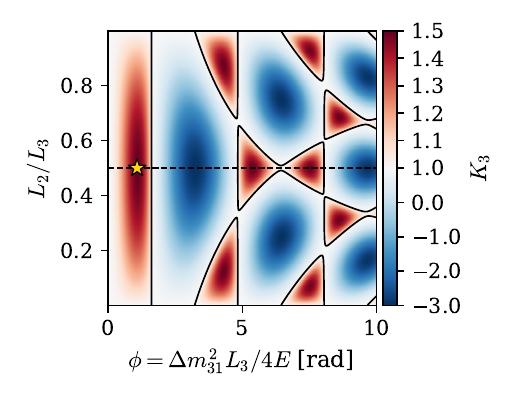}}
  \caption{Leggett--Garg parameter $K_3$ as a function of the total-baseline phase $\phi=\phi_{31}$ [Eq.~\eqref{eq:phi}] and of the relative position $L_2/L_3$ of the intermediate measurement:
  (a)~effective two-flavor description, Eq.~\eqref{eq:P2f}; (b)~exact three-flavor result, Eq.~\eqref{eq:K3master}. Red region violate the LGI; solid contours mark the classical bound $K_3=1$, the dashed line marks $L_2/L_3=1/2$, and the star marks the global maximum, $(\phi,L_2/L_3)\simeq(1.06,\,0.5)$ with $K_3\simeq1.493$. Away from the first ridge, the three-flavor landscape differs from the two-flavor one only through the slow $\Delta m^2_{21}$ modulation.}
  \label{fig:heatmap}
\end{figure*}

The violation depends only quadratically on the deviation from the symmetric point. Expanding about $r=1/2$ at $\phi=\pi/3$,
\begin{equation}
  \Kmax(r) \simeq \Kmax - \frac{2\pi^2}{9}\,\sin^22\theta_{\mu\mu}
  \Bigl(r-\frac12\Bigr)^2 .
  \label{eq:rtolerance}
\end{equation}
A misplacement $|r-1/2|=0.05$ (about $15$~km for $L_3=295$~km) reduces $\Kmax$ by only $0.005$; the exact values are $\Kmax=1.497$, $1.491$ and $1.475$ for $r=0.50$, $0.45$ and $0.40$. The full landscape of Eq.~\eqref{eq:K3master} in the $(\phi,r)$ plane is shown in Fig.~\ref{fig:heatmap}. The violation region ($K_3>1$) containing the absolute maximum forms a ridge centered on $r=1/2$.

\section{Maximal LGI violation and near-maximal $\theta_{23}$}
\label{sec:theta23}
At $r=1/2$, Eq.~\eqref{eq:K3master} becomes
\begin{align}
  K_3 &= 1+16\sum_{i<j} w_{ij}\,g(\phi_{ij}),
  \label{eq:K3half}\\
  g(x)&\equiv\cos x\,\sin^2\frac{x}{2} = \frac{\cos x-\cos^2x}{2} .
  \nonumber
\end{align}
For $\epsilon\to0$ the $(1,2)$ term vanishes, the $(1,3)$ and $(2,3)$ terms coincide, and $K_3=1+\sin^22\theta_{\mu\mu}\,(2\cos\phi-2\cos^2\phi)$, which is maximal at $\cos\phi=1/2$, i.e.\ $\phi=\pi/3$. Expanding Eq.~\eqref{eq:K3half} to first order in $\epsilon$ (Appendix~\ref{app:derivation}), we find
\begin{equation}
  \phi^{\rm opt} = \frac{\pi}{3}\left[1+\epsilon\,
  \frac{\Umu{2}}{1-\Umu{3}}\right]+\mathcal{O}(\epsilon^2).
  \label{eq:phiopt}
\end{equation}
Numerically,
Eq.~\eqref{eq:phiopt} gives $\phi^{\rm opt}=1.072$, in agreement with the exact maximum of Eq.~\eqref{eq:K3P} to better than $10^{-4}$. For $L_3=295$~km, the corresponding energy is
\begin{equation}
  E^{\rm opt}=\frac{1.267\,\Delta m^2_{31}L_3}{\phi^{\rm opt}}
  \simeq 0.88~\GeV ,
  \label{eq:Eopt}
\end{equation}
which is slightly higher than the first oscillation maximum at the far detector ($\phi=\pi/2$, $E\simeq0.60$~GeV) and close to the peak of the $2.5^\circ$ off-axis J-PARC flux. At this energy, the survival probabilities are $\Pmm(L_3/2)\simeq3/4$ and $\Pmm(L_3)\simeq1/4$.

Because the first-order term vanishes at the zeroth-order optimum, the value of $K_3$ at $\phi^{\rm opt}$ is unaffected by $\epsilon$ at first order:
\begin{equation}
  \Kmax = 1+\tfrac12\sin^22\theta_{\mu\mu}
        = \frac32-2\Bigl(\Umu{3}-\frac12\Bigr)^2
          +\mathcal{O}(\epsilon^2).
  \label{eq:Kmax}
\end{equation}
 The maximal violation of the LGI in $\numu$ \emph{disappearance}  is fixed by the same effective \emph{disappearance} amplitude, $\sin^22\theta_{\mu\mu}$, that is measured precisely in accelerator-based long-baseline and atmospheric neutrino experiments. The L\"uders bound $3/2$ is saturated if and only if $\Umu{3}=1/2$, i.e.\ if $\numu$ is an equal superposition of $\nu_3$ and of the orthogonal combination of $\nu_1,\nu_2$. The solar-scale neutrino mass-squared splitting is then invisible and the three-flavor system behaves as a maximally mixed qubit. With $\Umu{3}=\cos^2\theta_{13}\sin^2\theta_{23}$ this happens at
\begin{equation}
  \sin^2\theta_{23}=\frac{1}{2\cos^2\theta_{13}}\simeq0.511
  \quad(\theta_{23}\simeq45.6^\circ),
  \label{eq:theta23max}
\end{equation}
slightly in the upper octant rather than at exactly $\theta_{23}=\pi/4$. Around this point
\begin{equation}
  \Kmax \simeq \frac32-2\cos^4\theta_{13}
  \Bigl(\sin^2\theta_{23}-\frac{1}{2\cos^2\theta_{13}}\Bigr)^2 ,
  \label{eq:bowl}
\end{equation}
so that the departure from the bound is quadratic in the departure from effective maximal mixing. Thus a sizeable deviation of $\theta_{23}$ from the maximal costs small change in $\Kmax$ value.

\begin{figure}[t]
  \centering
  \includegraphics[width=\columnwidth]{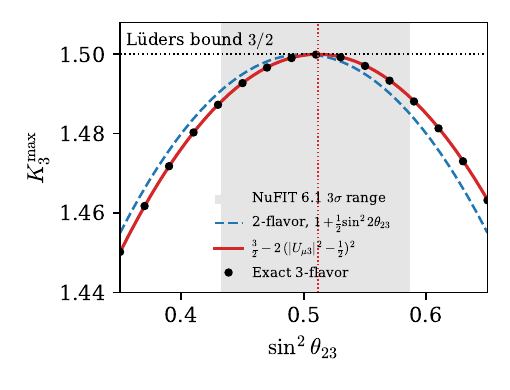}
  \caption{Maximal Leggett--Garg parameter for $L_2=L_3/2$ as a function of $\sin^2\theta_{23}$: exact three-flavor result (points), Eq.~\eqref{eq:Kmax} (solid), and the naive two-flavor expression $1+\tfrac12\sin^22\theta_{23}$ (dashed). The vertical dotted line  marks $\sin^2\theta_{23}=1/(2\cos^2\theta_{13})$, where the L\"uders bound $3/2$ is saturated. The shaded band indicates the approximate present $3\sigma$ range.}
  \label{fig:theta23}
\end{figure}
\noindent Fig.~\ref{fig:theta23} and Table~\ref{tab:theta23} show that over the whole currently allowed range of $\theta_{23}$, $\Kmax$ lies between $1.488$ and $1.500$. The analytic formula \eqref{eq:Kmax} reproduces the exact result to within $1\times10^{-4}$; the optimal energy changes by less than $0.1\%$ across this range.

\begin{table}[t]
  \caption{Maximal violation for $L_2=L_3/2$ and $L_3=295$~km as a function of $\theta_{23}$. ``Exact'' is the numerical maximum of Eq.~\eqref{eq:K3P} with the full three-flavor evolution in vacuum;
  ``Approx.'' is the analytic result in Eq.~\eqref{eq:Kmax}.}
  \label{tab:theta23}
  \begin{ruledtabular}
  \begin{tabular}{ccccc}
  $\sin^2\theta_{23}$ & $\sin^22\theta_{\mu\mu}$ &
  $\Kmax$ (Exact) & $\Kmax$ (Approx.) & $E^{\rm opt}$ [GeV] \\
  \hline
  0.432 & 0.9758 & 1.4879 & 1.4879 & 0.8788 \\
  0.470 & 0.9934 & 1.4967 & 1.4967 & 0.8786 \\
  0.500 & 0.9995 & 1.4997 & 1.4997 & 0.8785 \\
  0.512 & 1.0000 & 1.4999 & 1.5000 & 0.8784 \\
  0.550 & 0.9943 & 1.4971 & 1.4972 & 0.8782 \\
  0.587 & 0.9782 & 1.4890 & 1.4891 & 0.8780
  \end{tabular}
  \end{ruledtabular}
\end{table}

To compare, the same formula applied to other neutrino oscillation channels, treated as effective two-level systems, gives much smaller values: $\nu_e$ \emph{disappearance} driven by $\theta_{13}$ (reactor
experiments at $\sim1$--$2$~km) yields $\Kmax\simeq1+\tfrac12\sin^22\theta_{13}\simeq1.04$, and $\nu_e$ \emph{disappearance} driven by $\theta_{12}$ yields $\Kmax\simeq1.41$. Only the atmospheric sector, thanks to $\theta_{23}\simeq\pi/4$, brings neutrinos to the L\"uders bound.

It is worthy to note that the results above are insensitive to the poorly known parameters including CP violation phase and neutrino mass ordering. Since $\delta_{\rm CP}$ enters only through $\Umu{1,2}$, varying it over its full range changes $\Kmax$ by less than $3\times10^{-5}$ and $E^{\rm opt}$ by less than $0.8\%$. Assuming the inverted neutrino mass ordering, $m_3<m_1<m_2$, $\Kmax$ changes by less than $10^{-5}$ and $E^{\rm opt}$ shifts  by $1.0\%$. Constant-density matter effects ($\rho=2.6$~g/cm$^3$) along the $295$~km baseline change $\Kmax$ by $3.6\times10^{-4}$ and $2.6\times10^{-4}$ for neutrinos and antineutrinos, respectively.
It is essential to note that in matter of constant density the evolution is still generated by a time-independent Hamiltonian, so stationarity is
preserved. For DUNE-like baseline $L_3=1300$~km and $\rho=2.8$~g/cm$^3$, we find $\Kmax=1.494$ ($1.497$) for neutrinos (antineutrinos) at $E^{\rm opt}\simeq3.9$~GeV, so the LGI test can also be performed with DUNE experimental setup.

\section{A same-energy LGI test with two detectors}
\label{sec:twobaseline}
 For $L_2=L_3/2$, the two short intervals are equal, $L_2-L_1=L_3-L_2=L_3/2$, and by stationarity assumption $C_{12}=C_{23}$. Hence
\begin{equation}
  K_3(E) = 4\Pmm\!\left(\tfrac{L_3}{2},E\right)-2\Pmm(L_3,E)-1 ,
  \label{eq:K3twodet}
\end{equation}
which involves only the survival probabilities measured by a detector at $L_3/2$ and by a detector at $L_3$, at the same energy $E$. Each energy bin then constitutes a separate LGI test performed on a single, well-defined sub-ensemble of the beam. This is the closest analogue of the original Leggett--Garg protocol available for neutrinos, and it differs qualitatively from the energy-proxy method of
Refs.~\cite{formaggio2016violation,fu2017testing,alam2026exploring}, in which the three correlators are drawn from different energy bins of
a single detector.

\begin{figure}[t]
  \centering
  \includegraphics[width=\columnwidth]{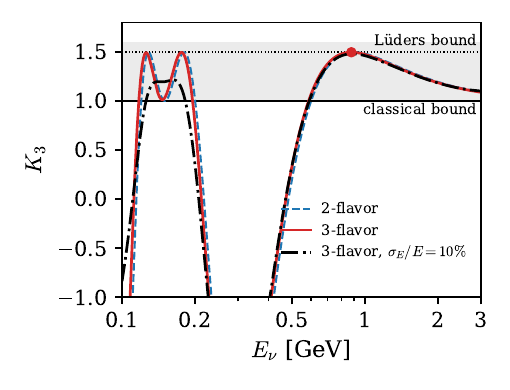}
  \caption{$K_3$ as a function of the neutrino energy for $L_3=295$~km and $L_2=147.5$~km in the effective two-flavor (dashed) and exact three-flavor (solid) descriptions, and after a Gaussian smearing with $\sigma_E/E=10\%$ applied to the three-flavor result (dash-dotted, flat flux assumed). The dot marks the maximum at $E^{\rm opt}=0.881$~GeV. The shaded band between the classical bound $K_3=1$ and the L\"uders bound $3/2$ is the region of quantum violation.}
  \label{fig:K3E}
\end{figure}

For Hyper-K, with $L_3=295$~km, the intermediate detector should be located at $L_2\simeq147.5$~km. In the window $0.72~\GeV\lesssim E\lesssim1.20~\GeV$, the predicted violation exceeds $K_3=1.4$, and $K_3>1$ for all neutrino energy $E\gtrsim0.59$~GeV (Fig.~\ref{fig:K3E}), so that the test is carried out in the bulk of the off-axis flux rather than in its tail. A Gaussian energy resolution of $10\%$ lowers the maximum only from $1.497$ to $1.481$ (a $3\%$ reduction of the quantum excess $K_3-1$) and moves it to $0.89$~GeV, whereas the secondary maxima at $E\simeq0.13$ and $0.18$~GeV merge into a single structure with $K_3\simeq1.2$.

The two-detector configuration has several advantages over a single-detector analysis.

\textit{---Common energy.} In Eq.~\eqref{eq:K3twodet}, the flux, the neutrino-nucleon interaction cross section, and the energy dependence of the detector response enter the two probabilities at the same energy. In the energy-proxy method, energy-dependent mismodeling of any of these quantities directly biases the differences between the correlators built from $K_3$.

\textit{---Coarse binning of neutrino energy cannot fake a violation.} A measured probability in a reconstructed-energy bin is a weighted average over true energies. If the weights are the same at both detectors, which requires the two detectors to see the same flux spectrum and to have a similar response, the measured $K_3$ is a linear combination of the $K_3(E)$ of Eq.~\eqref{eq:K3twodet}. Since the classical bound is preserved under linear combinations, energy smearing can only dilute,
and never create, a violation. In the energy-proxy method, the different correlators are averaged with different weights, and this protection is lost.

\textit{---In situ test of stationarity.} With $L_3=2L_2$, stationarity assumption in which  probabilities depend only on $L/E$,  predicts
\begin{equation}
  \Pmm(L_3/2,E) = \Pmm(L_3,2E) .
  \label{eq:stationarity}
\end{equation}
Comparing the spectrum at the intermediate detector with the spectrum at the far detector at twice the energy therefore provides a direct experimental check of the assumption on which every neutrino LGI test rests. In a single-detector analysis, stationarity condition can only be assumed.

\textit{---Independent detectors.} The two probabilities are measured in physically distinct detectors with independent statistical fluctuations and largely independent backgrounds, which simplifies the
covariance structure discussed in Ref.~\cite{groth2025neutrino}.

\textit{---Optimal violation by design.} The single-detector method probes only the slice of the $(\phi,r)$ plane allowed by the fixed geometry; the two-detector configuration can be designed to sit on the ridge of Fig.~\ref{fig:heatmap} and reach $\Kmax$ of Eq.~\eqref{eq:Kmax}. It is important to note that the intermediate detector does not perform a sequential measurement on the same neutrinos that later reach the far detector; it samples a statistically equivalent ensemble. The two-detector test thus shares with all neutrino LGI tests the reliance on stationarity and an ensemble interpretation; its advantage is that it removes the energy proxy and makes stationarity assumption testable.

To realize the linear combination property above, the intermediate detector should sample the same flux spectrum as Hyper-K, i.e.\ be located at the same $2.5^\circ$ off-axis angle with respect to the J-PARC beam axis. Along the straight line from J-PARC to Kamioka, the midpoint lies $L_3^2/(8R_\oplus)\simeq1.7$~km below the Earth's surface. However, at $147.5$~km the $2.5^\circ$ off-axis cone has a radius of about $6.4$~km, so that other azimuthal positions on the cone may be
reached at shallower depth, in analogy with the siting studies for a second Hyper-K detector in Korea~\cite{hyper2018physics}. Eq.~\eqref{eq:rtolerance} shows that the baseline itself need only be matched to within $\sim\pm10$~km. Residual differences in off-axis angle can be corrected using the measured near-detector flux. Here we consider an ideal location for the underlying physics test without justifying its practical consideration. 

\section{Simulated sensitivity at Hyper-Kamiokande}
\label{sec:simulation}

We simulate the two-detector configuration with
\globes{}~\cite{huber2005simulation,huber2007new}. The far detector is Hyper-K at
$L_3=295$~km with a fiducial mass of $187$~kt~\cite{hyper2015physics,abe2018hyper};
the intermediate detector is also a $187$~kt fiducial water Cherenkov detector at $L_2=147.5$~km, assumed to be identical in performance to Hyper-K. Both detectors see the $2.5^\circ$ off-axis J-PARC $\numu$ flux~\cite{abe2011t2k}. We select single-ring muon-like events, dominated by charged-current quasi-elastic interactions, and include as backgrounds non-quasi-elastic charged-current and
neutral-current events. Details of simulation can be found in Ref.~\cite{ngoc2026atmospheric}.  The energy response is described by the energy resolution function $\sigma(E)=\alpha \cdot E + \beta \cdot \sqrt{E}+\gamma$. For Hyper-K, $\alpha=3\%,\  \beta=\gamma=0$ is used unless stated. For comparison, we also show results without energy smearing. The spectra are binned in $50$~MeV bins of the reconstructed energy.  The Hyper-K design exposure is $2.7\times10^{22}$~POT ($1.3$~MW$\times10$~yr, split $1{:}3$ between $\nu$ and $\bar\nu$ modes~\cite{abe2018hyper}).

In each reconstructed-energy bin $k$ and for each detector $D$, we define the observed survival probability as the ratio of the oscillated to the unoscillated event rate,
\begin{equation}
  \hat P_{D,k} = \frac{N^{\rm osc}_{D,k}}{N^{0}_{D,k}},
  \qquad
  \delta\hat P_{D,k} = \frac{\sqrt{N^{\rm osc}_{D,k}}}{N^{0}_{D,k}} ,
  \label{eq:Phat}
\end{equation}
and, following Eq.~\eqref{eq:K3twodet},
\begin{align}
  \hat K_{3,k} &= 4\hat P_{{\rm mid},k}-2\hat P_{{\rm far},k}-1 ,
  \label{eq:Khat}\\
  \sigma^2_{K,k} &= 16\,\delta\hat P^2_{{\rm mid},k}
                  +4\,\delta\hat P^2_{{\rm far},k} .
  \nonumber
\end{align}
Here $N^0$ denotes the predicted no-oscillation spectrum which, in a
real experiment, is obtained from the flux and cross-section model constrained by the near detectors (ND280 and the Intermediate Water Cherenkov Detector~\cite{abe2018hyper}). In the ratio, the absolute flux normalization and the fiducial mass cancel for each detector. It is worthy to emphasize that we are using direct observable rather than extracted oscillation probability to keep the LGI test in a plain manner as much as possible. 

Two features of Eq.~\eqref{eq:Khat} are relevant for the design. First, the intermediate-detector probability enters with weight $4$ and, near $E^{\rm opt}$, $\Pmm(L_3/2)\simeq3/4$ while $\Pmm(L_3)\simeq1/4$. Second, the event rate at $L_2$ per unit mass is four times that at
$L_3$. The ratio of the two contributions to the variance is therefore the following
\begin{equation}
  \frac{16\,\delta\hat P^2_{\rm mid}}{4\,\delta\hat P^2_{\rm far}}
  \simeq \frac{16\times3/4}{4\times1/4}\,
  \frac{M_{\rm far}}{4M_{\rm mid}} = 3\,\frac{M_{\rm far}}{M_{\rm mid}} ,
  \label{eq:varratio}
\end{equation}
which is $\simeq3$ for $M_{\rm mid}=M_{\rm far}$. The statistical precision is thus shared between the two detectors at a similar level.

\begin{figure*}[t]
  \centering
  \subfloat[\label{fig:globes_full}]{%
    \includegraphics[width=0.48\textwidth]{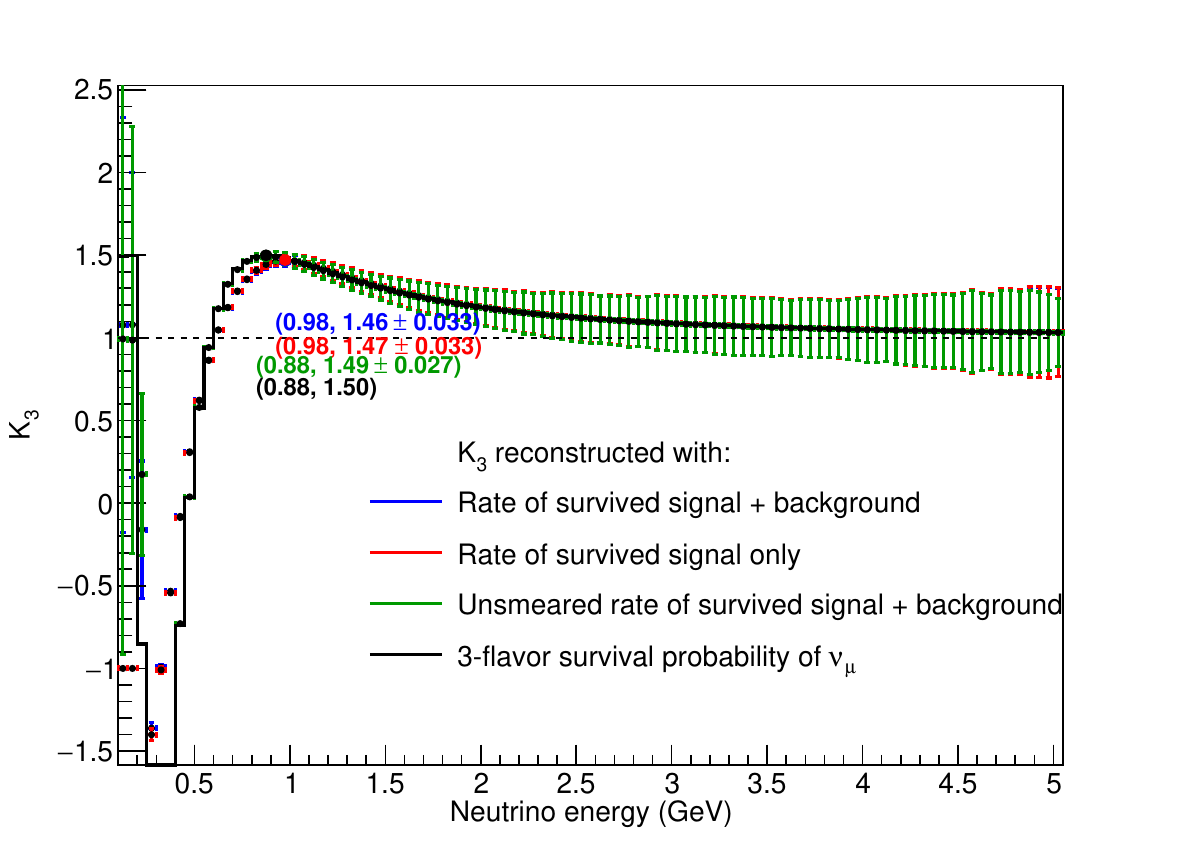}}
  \hfill
  \subfloat[\label{fig:globes_zoom}]{%
    \includegraphics[width=0.48\textwidth]{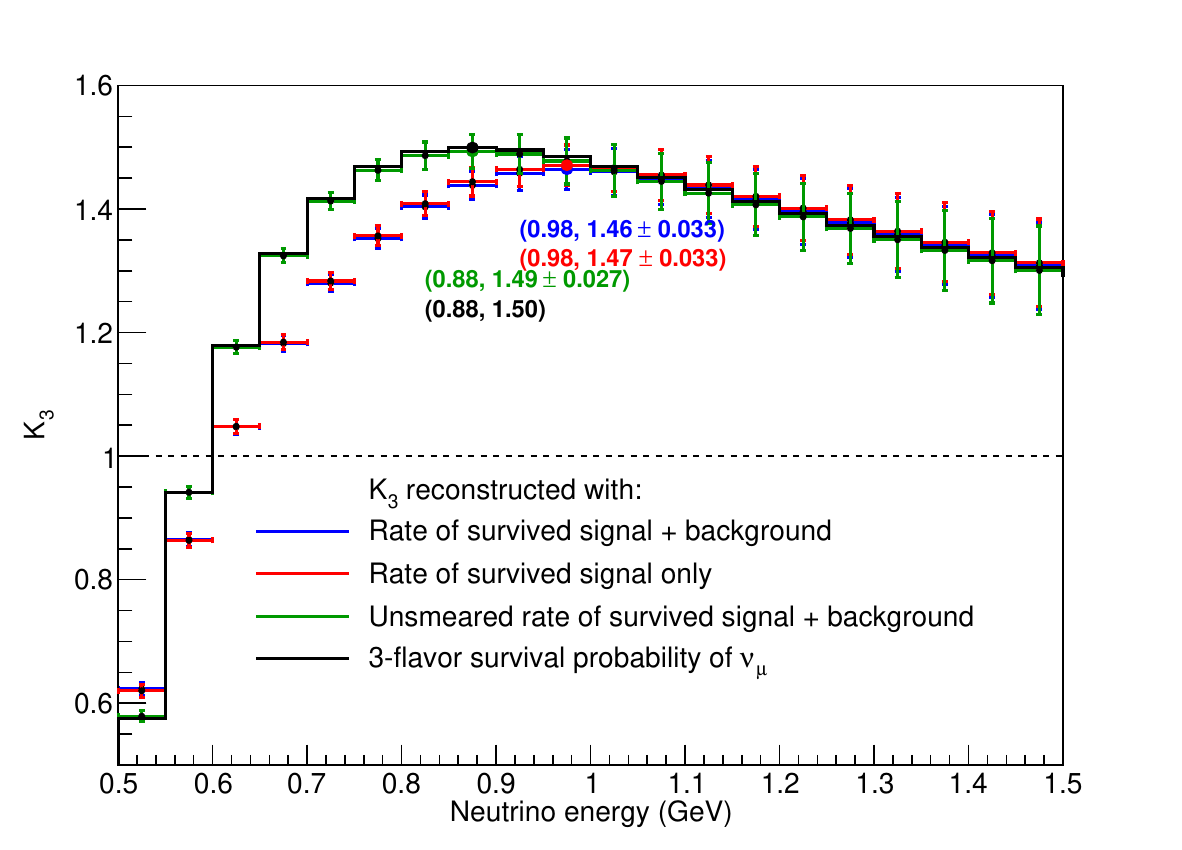}}
  \caption{Leggett--Garg parameter reconstructed from the \globes{}
  event rates of Hyper-K ($295$~km) and a $187$~kt intermediate detector ($147.5$~km) with Eq.~\eqref{eq:Khat}, (a)~over
  $0.1$--$5$~GeV and (b)~around the maximum. Red: signal only; blue: signal and background; green: signal and background without energy smearing; black: exact three-flavor prediction from the survival
  probability. Error bars are statistical ($1\sigma$). The labels give
  the energy (GeV) and value of the maximum.}
  \label{fig:globes}
\end{figure*}

Figure~\ref{fig:globes} shows the reconstructed $\hat K_3$. Without energy smearing the maximum, $\hat K_3=1.49\pm0.027$ at $0.88$~GeV, agrees with the analytic prediction of Eqs.~\eqref{eq:Eopt} and \eqref{eq:Kmax}. The energy reconstruction lowers the maximum slightly, to
$1.47\pm0.033$ (signal only) and $1.46\pm0.033$ (signal plus background), and shifts its maximal position to $0.98$~GeV. The shift is expected: $K_3(E)$ rises steeply below $E^{\rm opt}$ and falls slowly above it (Fig.~\ref{fig:K3E}), so averaging over a symmetric resolution function moves the maximum upward. Backgrounds change $\hat K_3$ by about $0.01$. Below $\sim0.5$~GeV the oscillations are too rapid to be resolved, consistent with Fig.~\ref{fig:K3E}, and the secondary maxima are washed out. Finer binning (35~MeV bin) and coarse binning (75~MeV bin) are also examined and it is found that the maximal position of $E^{\rm opt}$ is shifted less than 4\% while the uncertainty of $\Kmax$ can be varied from 0.022 to 0.041. 

The significance of the violation in the most sensitive bin is
\begin{equation}
  Z = \frac{\hat K_3-1}{\sigma_K} \simeq \frac{0.46}{0.033}\simeq14 .
  \label{eq:Z}
\end{equation}
Since $\hat K_3>1$ in all bins between $\simeq0.65$ and $\simeq1.5$~GeV, and the bins are statistically independent, a combined test over this range would yield a higher significance.

\begin{figure*}[t]
  \centering
  \subfloat[\label{fig:mh}]{%
    \includegraphics[width=0.48\textwidth]{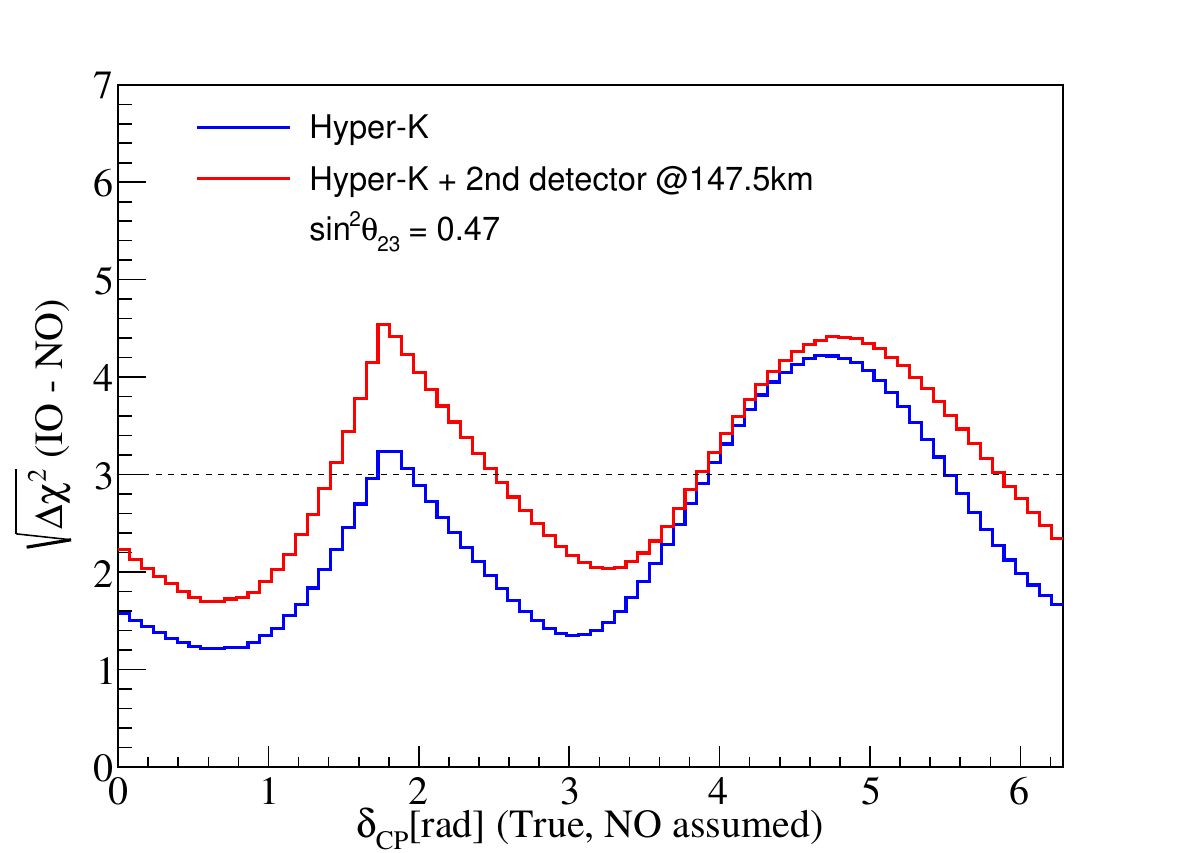}}
  \hfill
  \subfloat[\label{fig:cpv}]{%
    \includegraphics[width=0.48\textwidth]{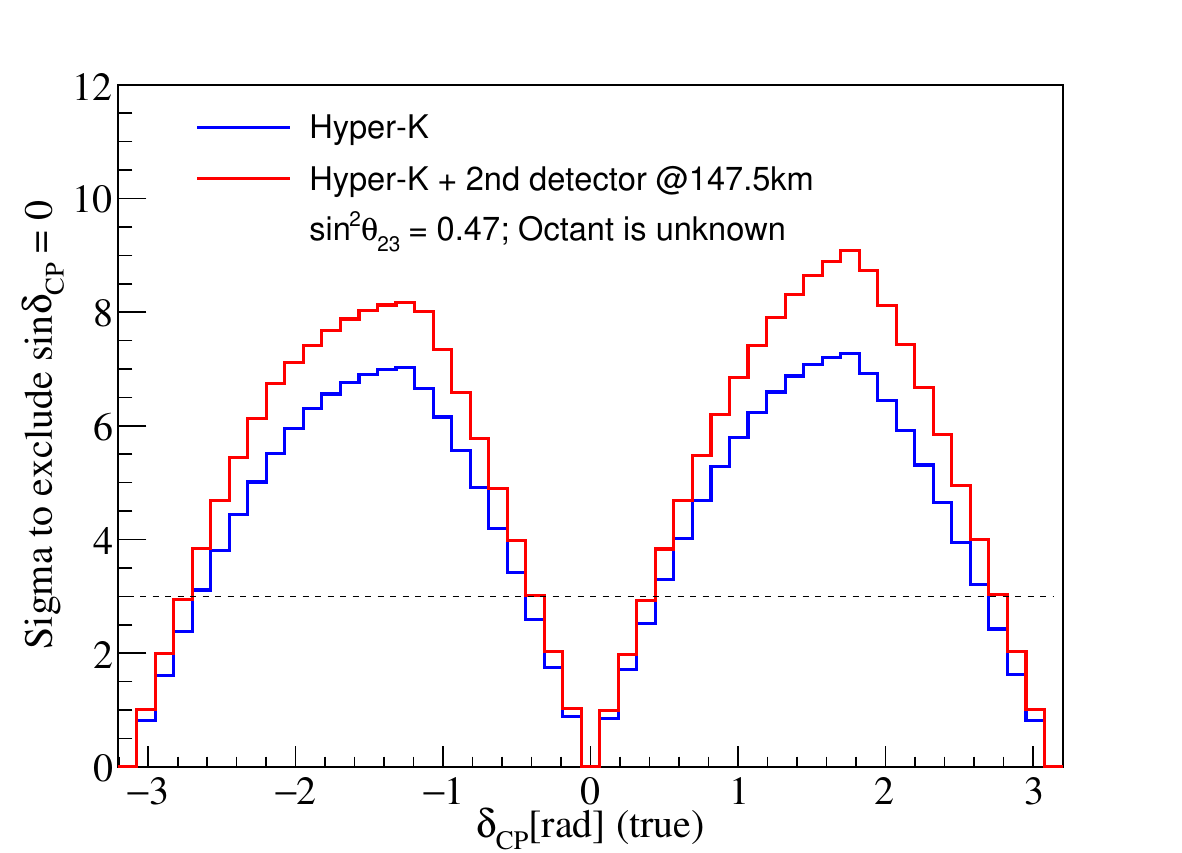}}
  \caption{Sensitivity of Hyper-K alone (blue) and of Hyper-K with the additional detector at $147.5$~km (red) to (a)~the neutrino mass ordering (true normal ordering) and (b)~CP violation, as functions of the
  true $\delta_{\rm CP}$, for $\sin^2\theta_{23}=0.47$.}
  \label{fig:physics}
\end{figure*}

Although designed for the LGI test, the intermediate detector also measures the $\nu_e$ \emph{appearance}  and $\numu$ \emph{disappearance}  spectra at half the baseline, where the oscillation phase and the size of the matter effect differ from those at Hyper-K. Fig.~\ref{fig:physics} shows that adding the $147.5$~km detector increases the expected sensitivity to the neutrino mass ordering, from $\sqrt{\Delta\chi^2}\simeq3.2$ to $4.5$ near $\delta_{\rm CP}\simeq\pi/2$ for $\sin^2\theta_{23}=0.47$, and the sensitivity to CP violation, with the maximal exclusion of $\sin\delta_{\rm CP}=0$ rising from about $7\sigma$ to $8$--$9\sigma$.

\section{Discussion}
\label{sec:discussion}

\textit{---What is really tested.} As in all neutrino LGI analyses, the test proposed here does not involve sequential measurements on the same particle. The correlators are inferred from ensembles of neutrinos detected at different baselines, and the inequality is derived under the joint assumptions of MR, NIM and stationarity. A violation therefore excludes the class of stationary macrorealistic models in
which the flavor of a propagating neutrino has a definite value at every point along its path and the evolution between points is governed by time-translation-invariant transition probabilities. The
two-detector configuration improves on existing tests in that stationarity, in the form of Eq.~\eqref{eq:stationarity}, becomes an experimentally verifiable statement, but it does not by itself close the clumsiness loophole~\cite{wilde2012addressing}. The relation of coarse-grained
measurements to macrorealism~\cite{kofler2008conditions} is also relevant here, since reconstructed-energy bins average over many oscillation phases at low energy.

\textit{---Systematic uncertainties.} The ratio estimator
Eq.~\eqref{eq:Phat} cancels the absolute normalization of each detector, and the common-energy construction removes the dominant energy-dependent flux and cross-section uncertainties from the
differences between correlators. The remaining uncertainties are those that differ between the two detectors: the energy scale, the selection efficiency, and the difference in the off-axis angle. The overall effect should be examined with the more sophisticated simulation of the experiment. 

\textit{---Antineutrinos.} Since $\Pmm=P_{\bar\mu\bar\mu}$ in vacuum under the CPT symmetr, the antineutrino-mode data provide an independent test with the same $\Kmax$; matter effects at $295$~km change this by less than $10^{-4}$.

\textit{---Other baselines.} The results of Secs.~\ref{sec:optimal} and \ref{sec:theta23} are baseline independent. For a DUNE-like baseline of $1300$~km the intermediate detector would be at $650$~km and the
optimal energy $E^{\rm opt}\simeq3.9$~GeV, within the on-axis wide-band flux~\cite{collaboration2020deep}.

\section{Conclusions}
\label{sec:conclusion}

We have shown that the Leggett--Garg parameter in $\numu$ disappearance takes the simple form $\Kmax=1+\tfrac12\sin^22\theta_{\mu\mu}=\tfrac32-2(\Umu{3}-\tfrac12)^2$ at the optimal configuration, up to corrections of second order in $\Delta m^2_{21}/\Delta m^2_{31}$. The near-maximal atmospheric mixing angle therefore brings neutrino oscillations to within $1.5\%$ of the L\"uders bound $3/2$, the largest LGI violation allowed by quantum mechanics for dichotomic measurements, and saturates it for $\sin^2\theta_{23}=1/(2\cos^2\theta_{13})$. The optimal intermediate measurement lies at half the baseline for any mixing parameters, and the corresponding optimal phase is
$\tfrac{\pi}{3}[1+\epsilon\,\Umu{2}/(1-\Umu{3})]$. These results are insensitive to $\delta_{\rm CP}$, to the neutrino mass ordering and to matter effects at the Hyper-K baseline.

The symmetric geometry allows for a qualitatively new test. With a far detector at $L_3$ and an intermediate detector at $L_3/2$, $K_3$ is obtained from two survival probabilities at the same energy, every energy bin becomes an independent LGI test, energy smearing can only reduce the violation, and stationarity assumption can be examined directly. For the J-PARC beam, an additional water Cherenkov detector at $147.5$~km on the Hyper-K off-axis cone would observe a LGI violation at $E\simeq0.9$~GeV with $\hat K_3\simeq1.46$--$1.47$ after detector effects, at high statistical significance, while improving the Hyper-K sensitivity to the mass ordering and to CP violation.

\begin{acknowledgments}
This work is funded by the National Foundation for Science and Technology Development (NAFOSTED) of Vietnam under Grant No. 103.99-2023.144.
\end{acknowledgments}

\appendix
\section{Derivation of the optimal phase and of $\Kmax$}
\label{app:derivation}

At $r=1/2$, Eq.~\eqref{eq:K3half} reads
\begin{equation}
  \frac{K_3-1}{16} = w_{13}\,g(\phi)+w_{23}\,g\bigl((1-\epsilon)\phi\bigr)
  + w_{12}\,g(\epsilon\phi).
\end{equation}
The last term is $w_{12}(\epsilon\phi)^2/4+\mathcal{O}(\epsilon^4)$ and contributes only at second order. Expanding the second term, $g((1-\epsilon)\phi)=g(\phi)-\epsilon\phi\,g'(\phi)+\mathcal{O}(\epsilon^2)$,
and defining $W\equiv w_{13}+w_{23}=\Umu{3}(1-\Umu{3})$,
\begin{equation}
  \frac{K_3-1}{16W} = g(\phi)-\epsilon\,\frac{w_{23}}{W}\,\phi\,g'(\phi)
  +\mathcal{O}(\epsilon^2).
\end{equation}
The zeroth-order maximum is at $g'(\phi_0)=0$, i.e.\ $\sin\phi_0(2\cos\phi_0-1)=0$, giving $\phi_0=\pi/3$ with $g(\pi/3)=1/8$ and $g''(\pi/3)=-3/4$. Writing $\phi^{\rm opt}=\phi_0+\delta\phi$ and requiring the derivative to vanish at first order gives $g''(\phi_0)\,\delta\phi-\epsilon(w_{23}/W)\,\phi_0\,g''(\phi_0)=0$, so
\begin{equation}
  \delta\phi=\epsilon\,\frac{w_{23}}{W}\,\phi_0
  =\frac{\pi}{3}\,\epsilon\,\frac{\Umu{2}}{1-\Umu{3}} ,
\end{equation}
which is Eq.~\eqref{eq:phiopt}. Because $g'(\phi_0)=0$, the first-order correction to the value of $K_3$ at the maximum vanishes, and
\begin{align}
  \Kmax &= 1+16W\,g(\pi/3)+\mathcal{O}(\epsilon^2) \nonumber\\
        &= 1+2\Umu{3}\bigl(1-\Umu{3}\bigr)+\mathcal{O}(\epsilon^2),
\end{align}
which is Eq.~\eqref{eq:Kmax}. Using $\Umu{3}=\cos^2\theta_{13}\sin^2\theta_{23}$
and expanding about $\Umu{3}=1/2$ yields Eq.~\eqref{eq:bowl}.

\bibliography{lgi_prd}

\end{document}